\documentclass[lettersize,journal]{IEEEtran}

\usepackage{array}
\usepackage{textcomp}
\usepackage{url}
\usepackage{verbatim}
\usepackage{epsfig,rotating,setspace,latexsym,amsmath,epsf,amssymb,amsfonts,bm,theorem,cite,caption,subcaption,enumerate,longtable,accents,graphicx,authblk,epstopdf,url,color,multirow,mathtools,comment,tabularx,physics,algorithm,dsfont}
\usepackage{algpseudocode}
\usepackage[short,c2]{optidef}

\DeclareMathOperator*{\argmax}{arg\,max}

\newcolumntype{Y}{>{\centering\arraybackslash}X}
\newcommand{\e}{{\mathbb{E}}}

\title{Timeliness: A Metric Whose Time Has Come}
\author{Sahan Liyanaarachchi \qquad Sennur Ulukus\\
         \normalsize Department of Electrical and Computer Engineering\\
         \normalsize University of Maryland, College Park, MD 20742\\
         \normalsize  \emph{sahanl@umd.edu} \qquad \emph{ulukus@umd.edu}}

\begin{document}

\maketitle

\begin{abstract}
With the evolution of modern communication technologies, there has been a paradigm shift in what is considered as the core requirements of the next generation of wireless communications. While early generations were focused on throughput and bit-error optimality, the modern generations consider timeliness of information as a core necessity that must be integrated into any modern communication system. In this regard, a variety of metrics such as \emph{binary freshness} (BF), \emph{age of information} (AoI) and \emph{version age of information} (VAoI) have been introduced throughout the literature for quantifying the timeliness/freshness of information. Even among these metrics, with the advent of 6G communications, multiple innovations have been made by incorporating various semantic aspects of communications, thus giving rise to a wide array of new freshness metrics such as \emph{age of incorrect information} (AoII), \emph{version innovation age} (VIA) and \emph{age of staleness} (AoS). All these metrics quantify how well the information of a source is mirrored at a remote destination. In other words, they measure how well we are tracking the information source. However, as we transition towards the modern era of computing and AI, we need to consider how well we can utilize the transmitted information to control systems in emerging applications, such as distributed compute farms, smart factories, digital twin systems, and autonomously-driving vehicle networks. This gives rise to a new set of metrics and impose new challenges in the world of remote estimation and utilization. In this paper, we study the evolution of these freshness metrics as the modern communications requirements shape the freshness landscape. In this paper, we provide an accessible introduction to the timeliness/freshness literature, survey some of the recent results, and present a list of future research directions.
\end{abstract}


\section{Introduction}
Communication technologies have rapidly evolved over the past few decades with every successive generation setting forth new standards to surpass the capabilities of their predecessor. As these system requirements shift, so have the design metrics used to evaluate their network performance. The very earliest generations  (1G/2G) were primarily focused on establishing real-time voice connectivity between endpoints and hence centered the system design around minimizing the end-to-end latency/delay subject to keeping bit-error guarantees. However,  with the dawn of the internet and mobile broadband in 3G and 4G networks, data-intensive applications such as video streaming became dominant. For such applications, via media buffering, moderate delays were tolerable, hence, throughput maximization emerged as the primary objective in those two generations.

\begin{figure}
\centering\begin{subfigure}[b]{\columnwidth}
	\centering
	\includegraphics[scale=0.7]{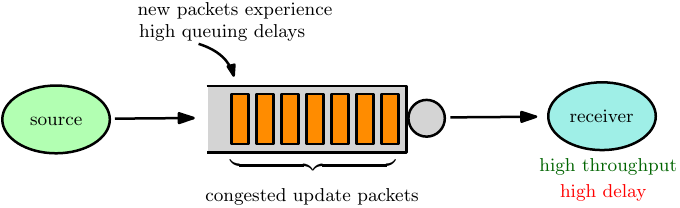}
    \caption{high throughput but high delay}
\end{subfigure}

\bigskip
\begin{subfigure}[b]{\columnwidth}
	\centering
	\includegraphics[scale=0.7]{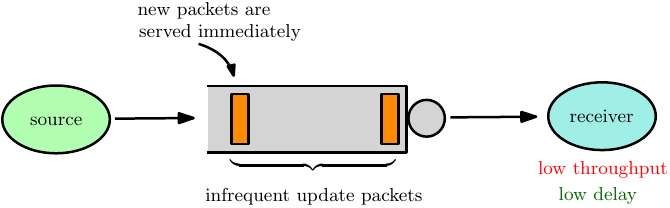}
    \caption{low delay but low throughput}
    \end{subfigure}
    \caption{Comparison between delay and throughput in communication systems.}
    \label{fig:delay_and_tp}
\end{figure}

These two designs metrics (i.e., delay and throughput) which were introduced in the first four generations were fundamentally different and had contrasting objectives. To illustrate the difference, consider the simple packet transmission link depicted in Fig.~\ref{fig:delay_and_tp}, which is modeled as a single-server queue. In here, update packets from an information source enter the queue and await transmission, where service time of the queue represents the transmission delay. If we receive frequent updates from the source, then the server will remain consistently busy yielding high throughput at the receiver. However, in this scenario any newly arriving update packets would experience long wait times in the queue. Conversely, if the update rate from the source is small, newly arriving packets often will find an empty queue and would almost immediately be served resulting in low packet delays but at the cost of low throughput. Since increasing update rates would cause queue backlogs to grow, simultaneously achieving high throughput and low delay is inherently conflicting.

\begin{figure}
    \centering
    \includegraphics[width=0.8\columnwidth]{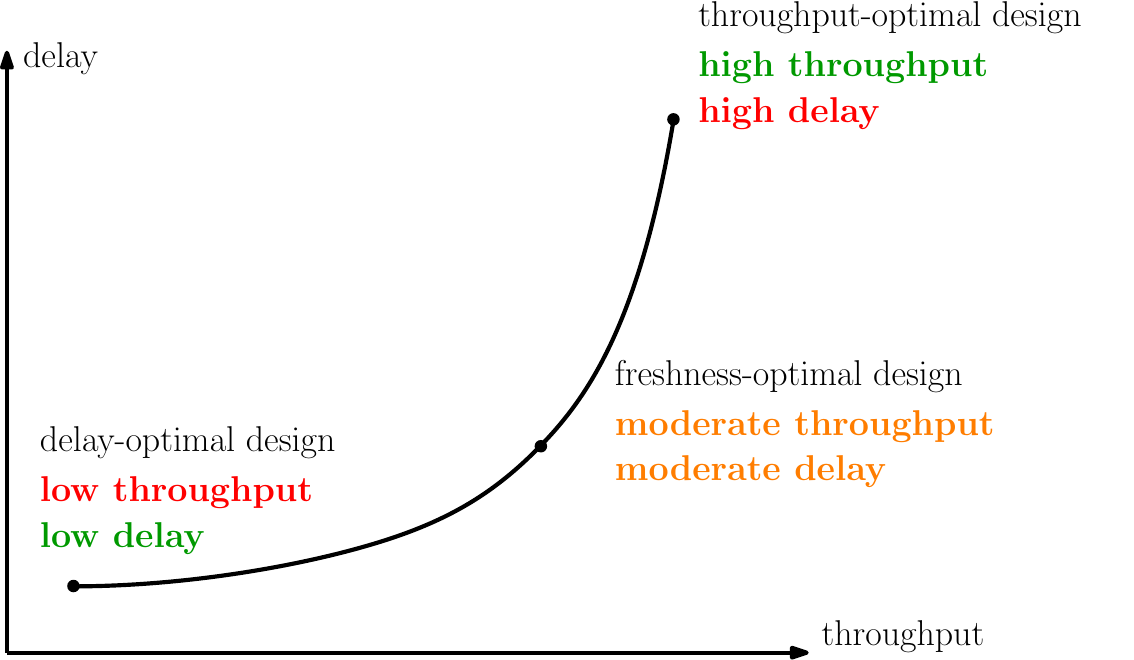}
    \caption{Operating points of different network design metrics.}
    \label{fig:operating_regimes}
\end{figure}

In the modern era, emerging real-time applications such as autonomous vehicular networks, smart factories, cislunar communications and augmented reality, demand situational awareness, and therefore, the availability of accurate and up-to-date information \cite{aoi_zero, AoI_self_drive, iot_aoi_2019, yuan_towards, sahan-cislunar}. For example, autonomous vehicular networks require vehicle telemetry, traffic signal states and pedestrian trajectories to be transmitted rapidly and be up-to-date, so that correct and safe control decisions can be made in real-time. A small miscalculation in such a system can lead to serious consequences, and therefore, the collected data must represent the most recent and accurate world-view of its environment. Neither a delay-optimal nor a throughput-optimal design can cater to this requirement. A high-throughput design would lead to stale data as a result of queuing delays, and a low-delay (hence, low-throughput) design would not have the most recent data. To address this limitation, freshness metrics such as \emph{age of information} (AoI), \emph{version age of information} (VAoI) and \emph{binary freshness} (BF), were developed \cite{age1, age2, yates2020age, rts2012, rtsms2012, lts2015, age_constrained_transmission, cyclic_scheduler_design, shared_servers, AoI_Markov, melih_BF_cache, melih_BF_gossip, melih_BF_Inf, melih_IF_CUS, nail_QS, yates21gossip, gossip_survey}. These timeliness metrics encapsulate both the update frequency and the packet latency, thus enabling the design of systems capable of operating in the moderate throughput and moderate delay regime as illustrated in Fig.~\ref{fig:operating_regimes}.

However, with the advent of 6G networks amidst the rapid advances in artificial intelligence (AI),  maximizing freshness alone is no longer sufficient. As the size and complexity of these large language models (LLMs) grow, limited computing resources and communication bandwidth must be allocated judiciously. Blind transmission of fresh updates regardless of their information content wastes these scarce resources. Consequently, significant focus has been put into the design of semantic and context-aware timeliness metrics such as \emph{version innovation age} (VIA), \emph{age of incorrect information} (AoII) and \emph{age of staleness} (AoS)\cite{AoII2019,AoII_Markov,semantic_aware_POMDP,VIA,VIA2,AoS}. These metrics help mitigate the wastage of communication bandwidth. However, they only represent how well the destination mirrors the information source. They do not consider how the received updates effectively support the down-stream decision-making and resource utilization. This necessitates the development of new metrics which encapsulate the utility of the down-stream tasks. For instance, when the down-stream task is submitting job requests to compute units, novel age-inspired design metrics such as \emph{age of job} and \emph{age of job completion} have emerged to address this necessity \cite{stavros_queue_stability, subhankar_task_preempt}. In this paper, we trace the evolution of the freshness metrics, illuminate the role it plays in remote estimation, and explore new design metrics which are necessary to meet the modern demands in the age of computing.

The remainder of this article is organized as follows. Section \ref{sec:freshness} provides an accessible review of foundational freshness metrics. Section \ref{sec:tracking} examines how these metrics have been used for tracking and remote estimation. Then, Section \ref{sec:utility} introduces utility-aware metrics and investigates the system design from a utility maximization viewpoint. Finally, we outline a few open research directions in this field.

\section{Freshness metrics}\label{sec:freshness}
One of the key necessities in any modern application is the need for timely updates. Timeliness can be viewed as a measure of how often we update and how long ago these updates were generated. To quantify the timeliness of information, a variety of freshness metrics have been introduced throughout the literature. In this section, we give an overview of the fundamental freshness metrics that are present in the literature.

\begin{figure}
    \centering
    \includegraphics[width=0.9\linewidth]{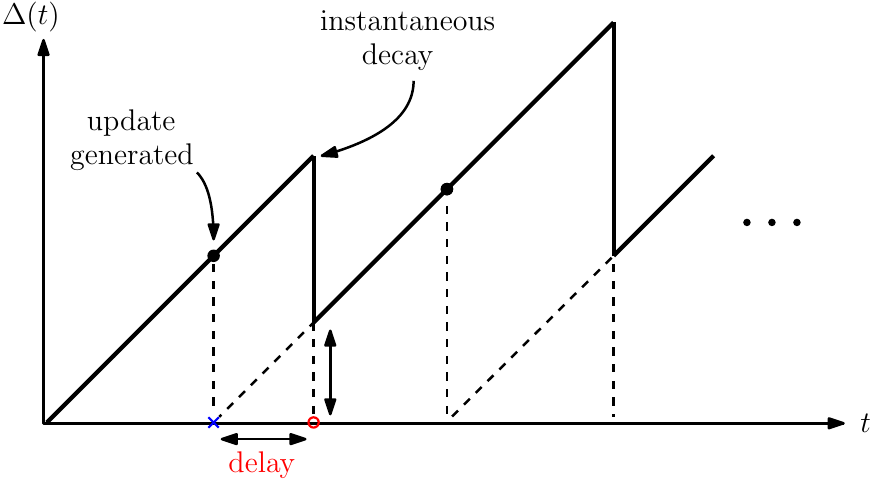}
    \caption{Evolution of the AoI process with time.}
    \label{fig:aoi_evo}
\end{figure}

\subsection{Age of Information (AoI)}
AoI was introduced in \cite{aoi_zero} as a metric designed to capture both how frequent the updates are obtained and how recent the obtained updates are. In other words, it quantifies the staleness of the update process by jointly accounting for throughput and delay. Since its introduction, this metric has been studied extensively throughout the literature \cite{age1, age2, yates2020age, rts2012, rtsms2012, lts2015, age_constrained_transmission, cyclic_scheduler_design, shared_servers, AoI_Markov} and has been the predominant metric of design in most modern communication systems. To formally define the metric, let us consider the simple status update system depicted in Fig.~\ref{fig:delay_and_tp}. Let $U(t)$ denote the generation time of the most recently received update at the receiver. Then, the instantaneous age of the system at time $t$, denoted by $\Delta(t)$, is given by $\Delta(t)=t-U(t)$. This measures how stale the information present at the receiver is when compared to the information present at the transmitter. 

The AoI process  $\Delta(t)$ is a stochastic process which increases linearly with time until a new update is received, and upon the reception of a new update, it instantaneously drops to the value equal to the delay of the received update, as illustrated in Fig.~\ref{fig:aoi_evo}. In most cases, the metric of interest is the average of this stochastic process which is given by,
\begin{align}
    \e[\Delta(t)]=\limsup_{T\to\infty}\frac{1}{T}\e\left[\int_{0}^T\Delta(t)\,\dd{t}\right].
\end{align}
The above expression can be viewed as the expected area under the AoI graph  over the considered time horizon. If the process is stationary and ergodic, then this is equivalent to the ratio between the average area of one AoI cycle (area of the AoI graph between two successive age drops) and its average cycle duration (time between two successive drops in AoI). Moreover, techniques such as the absorbing Markov chain (AMC) has also been proposed to find the exact distribution of the $\Delta(t)$ when in steady state \cite{AMC_method}.

\begin{figure}
    \begin{subfigure}[b]{\columnwidth}
        \centering
        \includegraphics[scale=0.8]{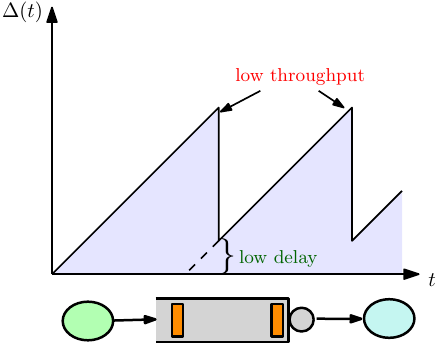}
        \caption{Delay-optimal design}
        \label{fig:ldlt}
    \end{subfigure}
    \hfill
        \begin{subfigure}[b]{\columnwidth}
        \centering
        \includegraphics[scale=0.8]{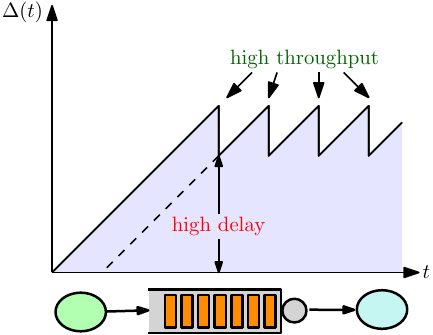}
        \caption{Throughput-optimal design}
        \label{fig:hdht}
    \end{subfigure}
    \hfill
    \begin{subfigure}[b]{\columnwidth}
        \centering
        \includegraphics[scale=0.8]{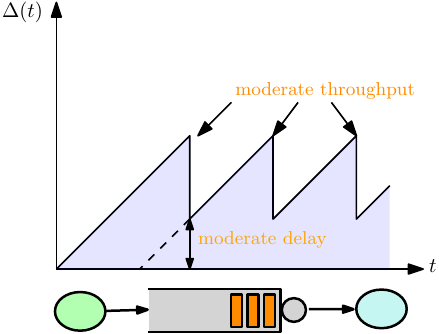}
        \caption{AoI-optimal design}
        \label{fig:mdmt}
    \end{subfigure}
    \caption{Variation of AoI with delay-optimal, throughput-optimal and AoI-optimal designs.}
    \label{fig:dvtva}
\end{figure}

Fig.~\ref{fig:dvtva} depicts how the traditional delay- and throughput-optimal designs affect AoI. As seen, neither a delay-optimal or throughput-optimal design lowers the average AoI, whereas an AoI-optimal design strikes a balance between delay and throughput, thus giving a more holistic view of the update process, lowering the AoI. 

\subsection{Version Age of Information (VAoI)}
\begin{figure}
    \centering
    \includegraphics[width=0.9\columnwidth]{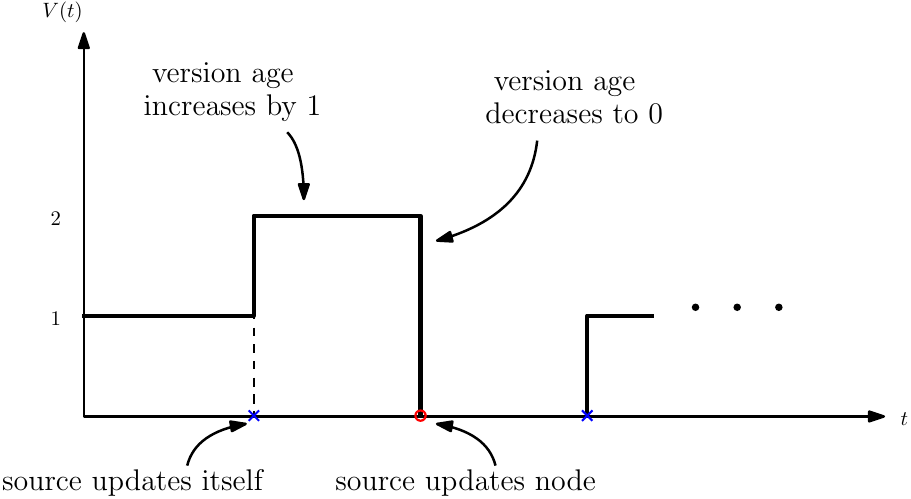}
    \caption{Evolution of the VAoI process with time.}
    \label{fig:vaoi_evo}
\end{figure}

VAoI was introduced as a metric to help quantify how fast information travels in information dissemination networks\cite{yates21gossip}. VAoI measures the disparity between the source information and the information at nodes of a network through the notion of \emph{versions}. Each time the source updates itself, its version number increases by one and whenever the source communicates this data to another node, its version number becomes equal to that of the source. Whenever a node receives an update from another node, the receiving node will update its version number to the higher of the two version numbers between the two nodes. The difference in version numbers between the source and a node is defined as the version age of that node. To define this precisely, let $N_S(t)$ be a counting process which denote the version number at the source at time $t$ and $N(t)$ denotes the version number present at the node at time $t$. Then, the version age of that node is given by $V(t)=N_S(t)-N(t)$. Fig.~\ref{fig:vaoi_evo} illustrates a sample path of the above process.

With the use of analytical frameworks such as stochastic hybrid systems (SHS) \cite{SHS, age_SHS} and considering a Poisson update process, the average version age of a variety of network topologies have been studied in the past, spanning from dense fully-connected networks, grids and ring networks \cite{gossip_nets, gossip_grid,gossip_ring}.

\subsection{Binary Freshness (BF)}
The BF metric is the simplest among the freshness metrics which captures the underlying semantics of the information source. Given a stochastic source $X(t)$ at the transmitter and its estimate $\hat{X}(t)$ maintained at the receiver, BF measures the disparity between $X(t)$ and $\hat{X}(t)$. Several variants of this metric have been studied throughout the literature \cite{melih_BF_cache, melih_BF_gossip, melih_BF_Inf, melih_IF_CUS,nail_QS}, three of which we define below.

\subsubsection{Fresh When Equal (FWE)}
Under the FWE definition, the estimator is assumed to be fresh at time $t$ when it is in sync with the source (i.e., $\hat{X}(t)=X(t)$). When the estimate is fresh the FWE metric will assume the value one and otherwise zero. Following this definition, we can express the expected freshness $\e[F_e]$ as,
\begin{align}
    \e[F_e]=\limsup_{T\to\infty}\frac{1}{T}\e\left[\int_0^T\mathds{1}\{X(t)=\hat{X}(t)\}\,\dd{t}\right].
\end{align}
The above definition is a proxy for error probability of our estimates and has been widely used as the freshness metric when studying Markov sources.

\subsubsection{Fresh When Sampled (FWS)}
In here, it is assumed that upon sampling, the sampled information can be immediately conveyed to the receiver without any delays and the estimator will use the received sample as its estimate until a new sample is obtained. Under this assumption, the estimator is assumed to be fresh whenever a sample is obtained; but it will remain fresh only until the source remains unchanged from the sampling moment. Once the source changes its value, the estimator is considered to be stale until a new sample is obtained even if the source syncs up to current value of the estimator at a later moment. As before, when the estimator is fresh, the FWS metric is one and otherwise zero. We will denote the average FWS metric as $\e[F_s]$ but will not give an expression similar to  FWE as it requires more parameters to be defined.

\subsubsection{Fresh When Close (FWC)}
This is a generalization of the FWE metric where the freshness scores are varied based on the semantic closeness of  $X(t)$ and $\hat{X}(t)$. In this case, the average FWC metric denoted by $\e[F_c]$ is given by,
\begin{align}
    \e[F_c]=\limsup_{T\to\infty}\frac{1}{T}\e\left[\int_0^TC(X(t),\hat{X}(t))\,\dd{t}\right],
\end{align}
where $C(X(t),\hat{X}(t))$ defines the semantic score function. Even though the name suggests binary, with a slight misnomer, the semantic score function is allowed to take any value in $[0,1]$ and is always set one when $X(t)=\hat{X}(t)$. This metric allows us to capture the underlying semantic relationships between source states.

\begin{figure}
    \centering
    \includegraphics[width=\columnwidth]{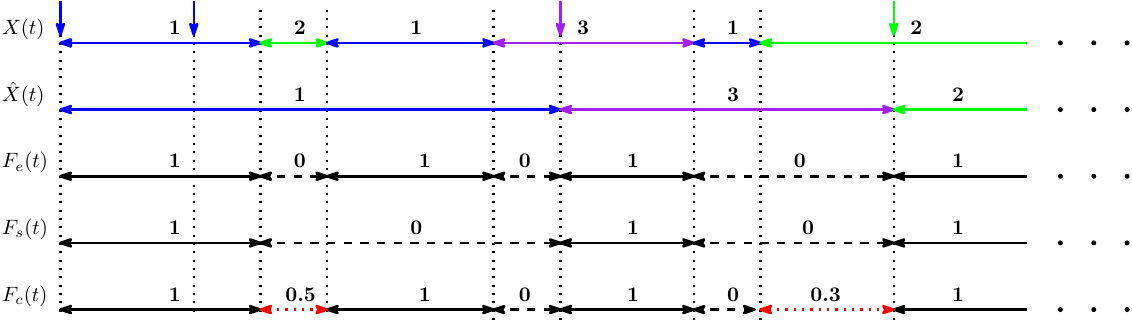}
    \caption{Difference between FWE, FWS and FWC metrics when tracking a $3$ state CTMC. In here, the downward arrows represent sampling points and the samples are assumed to be instantaneously sent to the receiver upon sampling. The estimator used is the martingale estimator defined in \eqref{eqn:mart_est}.}
    \label{fig:bf_metrics}
\end{figure}

Fig.~\ref{fig:bf_metrics} depicts how these metric vary when tracking a three-state continuous time Markov chain (CTMC). In general the above three metrics hold the following relationship: $\e[F_c]\geq\e[F_e]\geq \e[F_s]$. 

\subsection{Query Age of Information (QAoI)}
The AoI metric discussed previously is particularly useful only if receiver utilizes every update it receives. Thus it is a good design metric for push-based update systems (transmitter decides when to send data), however, it can lead to unnecessary sampling actions. An AoI-optimal policy would try to send more samples even though they may never be used at the receiver. To address this limitation, \cite{query_aoi} introduces the QAoI metric which samples the AoI process $\Delta(t)$ only at querying times. Let $t_{q,i}$ denote the arrival time of the $i$th query. Then, the expected QAoI is given by,
\begin{align}
    \e[\Delta_Q(t)]=\limsup_{T\to\infty}\frac{1}{T}\e\left[\sum_{i:t_{q,i}\leq T}\Delta(t_{q,i})\,\dd{t}\right].
\end{align}
This notion of freshness is particularly useful in pull-based update systems in resource constrained environments where unnecessary sampling may lead to resource wastage. This idea of evaluating freshness only at querying times have also been extended to other metrics such as VAoI \cite{query_vaoi}.

\subsection{Age and Semantics}
As highlighted in the previous section, if the transmitted information is not useful to the receiver, then the AoI metric would unnecessarily penalize the sampling process. This drawback is apparent in remote estimation settings. In \cite{ys19}, the authors show that an AoI-optimal policy is not the best candidate to minimize the mean-squared error (MSE) when remotely tracking a Wiener process. Moreover, \cite{unified_sampling} shows that AoI is suboptimal for minimizing the status error when remotely estimating Markovian sources. The main issue with the AoI metric is that it is oblivious to the internal dynamics of the information source. This prompted the need to develop freshness metrics that can also incorporate the underlying semantics of the source. In here, we discuss three such metrics.

\subsubsection{Age of Incorrect Information (AoII)}
This metric, which was introduced in \cite{AoII2019}, directly addresses the above limitation of AoI by introducing an age penalty that penalizes only when there is an estimation error between the stochastic source $X(t)$ and its estimate $\hat{X}(t)$. In particular, the age penalty would increase as long as there is an error an would drop to zero when the estimation error is zero. Let $g(X(t),\hat{X}(t))$ denote the estimation error at time $t$ and denote by $W(t)$, the last time instance in which $g(X(t),\hat{X}(t))$ was zero. Let $f(t)$ be any increasing function in $t$. Then, the instantaneous AoII at time $t$ is give by,
\begin{align}
    \Delta_{I}(t)=f(t-W(t))\times g(X(t),\hat{X}(t)),
\end{align}
where in most cases the function $g(X(t),\hat{X}(t))=\mathds{1}\{X(t)=\hat{X}(t)\}$ and $f(t)=t$. This metric captures the notion of fresh informative updates and would not penalize the sampling processing if our estimates have perfect knowledge about the information source.

\begin{figure}[t]
    \centering
    \includegraphics[width=0.8\columnwidth]{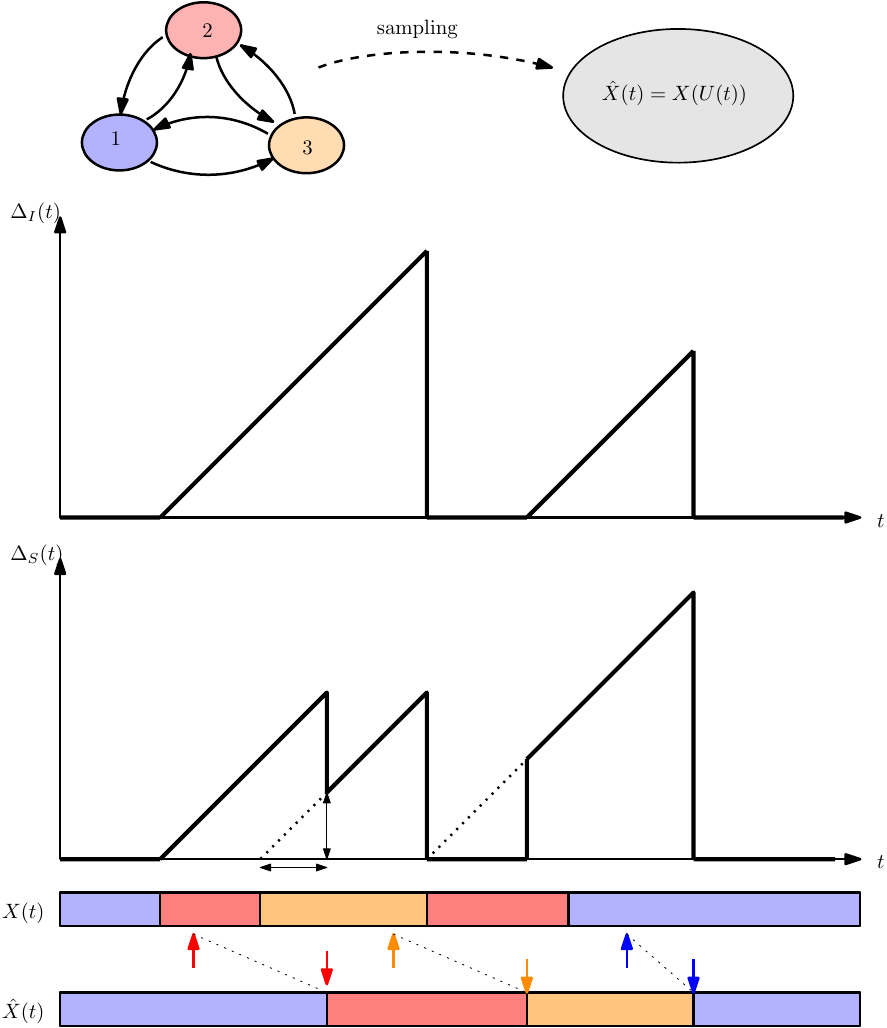}
    \caption{AoII vs AoS when monitoring a three-state Markov chain under a martingale estimator. In here the upward arrows represent sampling point and the downward arrows represent when those samples were received.}
    \label{fig:aos_evo}
\end{figure}

\subsubsection{Age of Staleness (AoS)}
Even though AoII metric was introduced as an alternative for AoI in remote estimation settings, in scenarios where the estimates and the source never sync up due to delays and frequent changes in the source, the AoII metric can be unbounded. To circumnavigate this problem a new metric coined as AoS was introduced in \cite{AoS} which measures how far behind our current estimates are with respect to the source process. More precisely, the instantaneous AoS at time $t$ is given by,
\begin{align}
    \Delta_S(t)=t-H(t),
\end{align}
where $H(t)=\max\{t'|X(t')=\hat{X}(t),t'\leq t\}$. Fig.~\ref{fig:aos_evo}, illustrates the difference between AoS and AoII metrics when monitoring a three-state Markov source under the martingale estimator defined in \eqref{eqn:mart_est}.

\subsubsection{Version Innovation Age (VIA) and Age of Incorrect Version (AoIV)}
These are two extensions of the previously discussed VAoI metric. The VAoI metric solely relied on the changes to the information source disregarding the actual information content. To address this limitation the VIA and AoIV metrics were introduced in \cite{VIA,VIA2} for monitoring Markovian information sources in the discrete domain. These two metrics are defined as follows,
\begin{align}
    &\text{VIA}(t+1)]=\nonumber\\&\begin{cases}
        \text{VIA}(t),&\text{if}~X(t)=X(t+1), h(t+1)=0,\\
        \text{VIA}(t)+1,&\text{if}~X(t)\neq X(t+1),h(t+1)=0,\\
        0,&\text{if}~h(t+1)=1,
    \end{cases}\\
   & \text{AoIV}(t)=\nonumber\\&\begin{cases}
    \text{AoIV}(t),&\text{if}~X(t+1)=X(t), X(t+1)\neq\hat{X}(t+1),\\
    \text{AoIV}(t)+1,&\text{if}~X(t+1)=X(t), X(t+1)\neq\hat{X}(t+1),\\
    0,&\text{if}~X(t+1)=\hat{X}(t+1),
    \end{cases}
\end{align}
where $h(t)=1$ denotes the event that the information was successfully conveyed to receiver at time $t$.  To elaborate on the above equations, VIA only considers that the source version increases only if it truly changes to a different state, and AoIV considers the difference in versions only when the estimate and the source are out of sync. These aspects add the semantic dimension to the VAoI metric.

\subsection{Quantum Networks}
With the development of quantum networks where packets are routed via quantum switches with the use of entangled qubits, new metrics have emerged to quantify the timeliness of such networks. One such metric is the age of entanglement establishment (AoEE) which was introduced in \cite{aoee}. In this work, a quantum switch is shared among several clients and different subsets of clients are linked up via entanglement. Here, AoEE of particular subset of users is defined as the time elapsed since that subset of users got last linked up. \cite{aoe,aoqi} are other works that discuss timeliness in quantum technologies.

\section{Tracking and Remote Estimation}\label{sec:tracking}
In Section \ref{sec:freshness}, we saw how the freshness metrics have transformed over the past decade and a half. Now, we explicitly focus on the role they play in remote estimation. Remote estimation is the process of remotely monitoring a stochastic source across different spatial localities usually through a communication channel subject to practical constraints such as delays, packet errors and sampling constraints.  As seen in the previous section, the definition of freshness often relies on the estimator used at the receiver. Therefore, to better understand the role freshness plays in these applications, we will first overview various estimators considered throughout the literature in these remote estimation applications explicitly focusing on Markovian sources. Then, we will highlight a few key insights on freshness for remote estimation under push-based and pull-based communication architectures separately.

\subsection{Estimators}
Throughout the freshness literature, the most commonly used estimator is the \emph{martingale} estimator which simply uses the most recently received state as its estimate. The main reason behind this provision is due its simplicity and ease of analysis. However, this estimator can be far from optimal, especially in pull-based update system. In contrast, the estimation literature often relies on the non-martingale estimates (e.g., maximum aposteriori (MAP) estimator) to minimize  the state estimation error. However, from a freshness lens, these non-martingale estimators may be difficult to analyze and may not result in tractable solutions. For example, \cite{beyond_martingale} shows that the MAP estimator which is optimal for state estimation error in Markov sources, sometimes exhibits oscillatory behavior if the underlying CTMC is  non-time-reversible. Such systems may be analytically cumbersome to handle if these oscillations persist indefinitely. To this end, there exists a few works which aim to utilize these non-martingale estimators for freshness optimization\cite{structured_est, multi_stage_est, ismail_map}. In here, we go over the definitions of the commonly used martingale estimator and discuss a few estimators which have been introduced with the aim of bridging the gap between optimality of estimates and the analytical tractability of freshness metrics for Markovian sources.

\subsubsection{Martingale Estimators}
Let $\hat{X}_M(t)$ denote the martingale estimator and let $G(t)$ denote the sampling time of the most recently received sample. Then, $\hat{X}_M(t)$ is defined as follows,
\begin{align}
    \hat{X}_M(t)=X(G(t)). \label{eqn:mart_est}
\end{align}
The martingale estimator will retain the most recently received state sample as its estimate until a new sample is obtained.

\subsubsection{$\tau$-MAP Estimator}
This estimator was motivated by the following observation made in \cite{structured_est}. For a finite state irreducible CTMC, if its stationary distribution $\bm \pi=\{\pi_i\}_i$ has a unique maximum, then $\exists \tau^* <\infty$ such that the MAP estimator is constant after time $\tau^*$ has elapsed from the last sampling instance, irrespective of the sampled state. Based on the above observation, this estimator was constructed to shift between the martingale estimator and the MAP estimator based on the time elapsed since the last sampling. In particular, it will use the martingale estimator when the sample is fresh and shift to the MAP estimator when it becomes stale. Following this definition, the $\tau$-MAP estimator can be defined as follows. Let $\hat{X}_\tau(t)$ denote the $\tau$-MAP estimator and let $\delta(t)$ be the time elapsed since the last sample was taken, i.e., $\delta(t)=t-G(t)$, which we will also refer to as the age of the estimator. Let $i^*=\argmax_{i}\pi_i$ which will be the MAP estimator after $\tau^*$ time has elapsed if the CTMC has a unique stationary maximum. Then, the $\tau$-MAP estimator retains the previous sample until a new sample is obtained or until $\delta(t)>\tau$. If $\delta(t)>\tau$, then it will change its estimate to $i^*$. Thus, $\hat{X}_\tau(t)$ is defined as follows,
\begin{align}
    \hat{X}_\tau(t)=\begin{cases}
        X(G(t)),& \text{if}~ \delta(t)\leq \tau,\\
        i^*,& \text{if}~ \delta(t)> \tau.
    \end{cases}
\end{align}

\subsubsection{$p$-MAP Estimators}
The above two-stage approximation of the MAP estimator was extended in \cite{multi_stage_est} through the following observation: for time-reversible CTMCs, the MAP estimator is always a piece-wise constant function with \emph{finitely} many stages. This implies that the MAP estimator will again be constant after some finite time. Moreover, until that finite time it will only oscillate finitely many times. This led to the development of the $p$-MAP estimator which is defined as follows. Suppose our most recent sample indicated that our process was in state $i$. Then, the estimator will evolve through at most $K_i$ stages (each stage corresponds to a time interval in which the estimate remains constant) before the next sampling instance.  Let $\{\tau_{i,0},\tau_{i,1},\dots,\tau_{i,K_i}\}$   with $\tau_{i,0}=0$, $\tau_{i,K_i}=\infty$ and $\tau_{i,k}\leq \tau_{i,k+1}$, denote the partition for our sequence of intervals. Then, interval $[\tau_{i,k},\tau_{i,k+1})$ represents the $k$th stage of our estimator if the most recently sampled state was $i$. Now, based on the age of the estimate $\delta(t)$, the $p$-MAP estimator is defined as,
\begin{align}
    \hat{X}_p(t)=\sum_{k=1}^{K_{i(t)}}\Gamma_{i(t),k}\mathds{1}\left\{\delta(t)\in \left[\tau_{i(t),k-1},\tau_{i(t),k}\right)\right\},
\end{align}
where $i(t)=X(G(t))$, $\Gamma_{i,1}=i$, and  $\Gamma_{i,k}$ for $k>1$ can be chosen either to maximize freshness or minimize estimation error based on the sampling process that is employed.

\begin{figure}
\centering
\begin{subfigure}[b]{\columnwidth}
	\centering
	\includegraphics[scale=0.8]{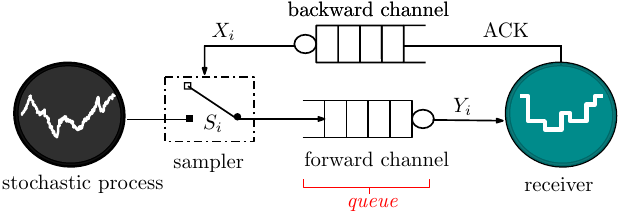}
    \caption{Push-based update systems}
    \label{fig:push_sys}
\end{subfigure}

\bigskip \bigskip
\begin{subfigure}[b]{\columnwidth}
	\centering
	\includegraphics[scale=0.65]{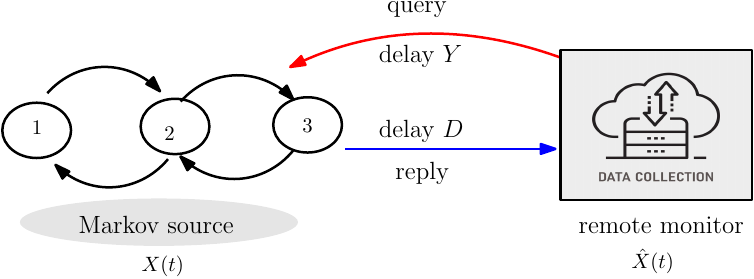}
    \caption{Pull-based update systems}
    \label{fig:pull_sys}
    \end{subfigure}
    \caption{General system models for pull-based and pushed-based communications.}
    \label{fig:push_v_pull}
\end{figure}

\subsection{Push-Based Update Systems}
In push-based communication systems, the sampler is present at the transmitter's side where it proactively takes the sampling decisions often with the perfect knowledge of the source status. The communication links in these systems are commonly modeled as a queue where the service time of the queue corresponds to the transmission delays. The general system model for this setting is depicted in Fig.~\ref{fig:push_sys}. In here, we will briefly summarize how freshness has been utilized for such systems.

\subsubsection{Generate-at-Will (GAW) and Random Arrivals}
In a GAW model, the sampler has the freedom to take samples whenever it deems necessary and subject these samples to transmission. In such systems, the fundamental problem is whether to sample or not based on the history of our process. This problem was extensively studied in \cite{ys17}, where the authors show that a waiting-based sampling policy is optimal to minimize AoI. They show that when the feedback channel is instantaneous, sampling should be done only after the previous sample has completed its transmission and the waiting time to obtain the next sample is governed by threshold structure. This work was later extended by \cite{early_sample} to the setting with delayed feedback where they show that an early sampling strategy (i.e., sample before receiving acknowledgments) is better suited for that scenario. In a random arrival model, a separate stochastic process brings in the updates from the source and the transmitter must decide whether to submit the new sample for transmission or not. When the packets are buffered, these require the design of buffer management policies as well. Random arrival models have been widely studied under various network topologies and buffer management policies \cite{Yates_tadam_queues,Yates_parallel_queues,buffer_mngmt}. 

\subsubsection{AoII and Multi-Threshold Structures}
For remote estimation problems with Markov sources, AoII has been a versatile metric that captures both the timeliness of communication and the underlying semantics of the source. Unlike in the AoI metric, where single threshold policies were optimal, when optimizing for AoII, state-dependent threshold structures are required. The work in \cite{ismail_aoii_multi_thresh} shows that under exponential transmission delays and instantaneous feedback, to minimize the AoII when monitoring a finite-state CTMC, one must employ a threshold-based waiting policy where the threshold depends both on the current state of the source and its current estimate at the receiver. Therefore, traditional graph based techniques to find the AoII is no longer feasible for such systems and one must resort to techniques such as the AMC method to model the AoII in such systems\cite{ismail_aoii_amc}.

\subsubsection{Preemptive Systems}
Preemption is the process of replacing the current packet in transmission/service with a new packet that was recently generated. Whether to preempt or not is an overarching problem in push-based update systems when freshness is concerned. This problem was studied in \cite{subhankar_preempt} in the discrete domain with GAW model, where they show that these preemption decisions heavily depend on the distribution of the service times, more specifically, on the hazard probabilities. If $Y$ is the distribution of the service time, then the hazard probability $q_n=\mathds{P}(Y=n|Y>n-1)$ defines the probability that the service will complete in the next time slot. It is shown that, if these $q_n$s are decreasing in $n$, then an \emph{always-preempt} policy is optimal and  if $q_2>q_1\geq q_n$ for $n>2$, then an optimal preemption policy follows a two threshold structure, where the first threshold is on the age of the system below which we should always preempt, and above that threshold one should wait until the packet age exceeds the second threshold in order to preempt. This problem was later studied under a random arrival model in the discrete domain in \cite{preemption_revisited} and under heavy-tailed distributions in the continuous time domain \cite{heavy_tail_preemption} where similar observations were made.

\subsection{Pull-Based Update Systems}
In pull-based systems, the sampling decisions are made at the receiver's side often without the perfect knowledge of the source status. In this case, the sampler has to use its estimates about the source status to make these sampling decisions. This is mainly done via a process called query-based sampling. Based on its current estimates the receiver sends queries to the information source requesting its status. Upon reception of a query the source responds back its status. Fig.~\ref{fig:pull_sys} illustrates the general system model in this setting.

\subsubsection{Instantaneous Feedback}\label{sec:pull_query_inst}
Query-based sampling has been extensively studied for remotely monitoring Markov sources. One common assumption in most of these works is the presence of instantaneous feedback. Upon receiving a query, the sampled information is assumed to be instantly conveyed to the receiver. Therefore, at sampling instances, the receiver has the perfect knowledge of the source. Under this assumption, \cite{nail_QS} studies the problem of monitoring multiple heterogeneous CTMCs with a constraint on the total sampling budget. In here, inter-query/sampling times are assumed to follow an exponential distribution. Moreover, a martingale estimator is used as the estimator for simplicity. Let $\mu$ represent the sampling rate, and $Q$ and $\bm \pi$ represent the generator matrix and the stationary distribution of the CTMC, respectively. By using the fact that the $(X(t),\hat{X}(t))$ also forms a CTMC, they show that the average BF under the FWE definition is given by,
\begin{align}
    \mathbb{E}[F_e]	& = \mu \pi \, \text{diag}[(\mu I - Q)^{-1}],
\end{align}
where $\text{diag}[\cdot]$ extracts the diagonal of the matrix argument. For time-reversible CTMCs, the above expression reduces to a convex fractional function of $\mu$ which is expressed as,
\begin{align}
 	\mathbb{E}[F_e] & = 1 - \sum_{j=1}^{K-1} \frac{a_j}{\mu + d_j},
	\end{align} 
where $a_j>0$ are constants and $d_j>0$ are the negative of the non-zero eigenvalues of $Q$. When $N$ sources are involved, this leads to the following optimization problem,
     \begin{maxi}
	{\mu_n \geq 0}{1 - \sum_{n=1}^{N} \sum_{j=1}^{K_n - 1} \frac{w_n a_{n,j}}{\mu_n + d_{n,j}}} 
	{\label{eqn:Optimization1}}
    {}
	\addConstraint{ \sum_{n=1}^{N} \mu_n}{\leq \Lambda}.
\end{maxi}
The above optimization illuminates the following interesting result. Increasing the sampling rate of an individual source always increases its freshness. However, when the sampling budget is tight, we must not sample fast changing sources at all. The same procedure was used to acquire freshness expressions under FWS and FWC metrics as well.

\subsubsection{Feedback Delays}\label{sec:query_delays}
In a more practical setting, the delays in the feedback path must also be accounted for when analyzing freshness. Moreover, non-martingale estimators must also be considered. For Markov sources, the work in \cite{query_delays} studies this exact problem when queries as well as their responses are delayed and follow general service time distributions. The only assumption made is that the sampling decisions are not proactive. That is, a new sample is taken only after receiving the response to its previous query. In this scenario, one has to decide when to take the next sample, based on the previously received sample and how long ago that observation was made (i.e., the perceived age of the estimates). They show that, even in the absence of a sampling rate constraint, one should not immediately take the next sample upon receiving the response to the previous sample when there are feedback delays. Instead, one should wait for sometime before sampling after receiving a response. In particular, if $P_{i,j}(t)$ represents the transition matrix at time $t$ of the CTMC  and $p(t)=\sum_{i=1}^S\pi_i P_{i,\hat{X}(t)}(t)$, then the waiting time follows a threshold structure if the function $p(t)$ is monotonically decreasing and the distributions of the delays are absolutely continuous with respect to the Lebesgue measure.

\begin{figure}
    \centering
    \includegraphics[width=\columnwidth]{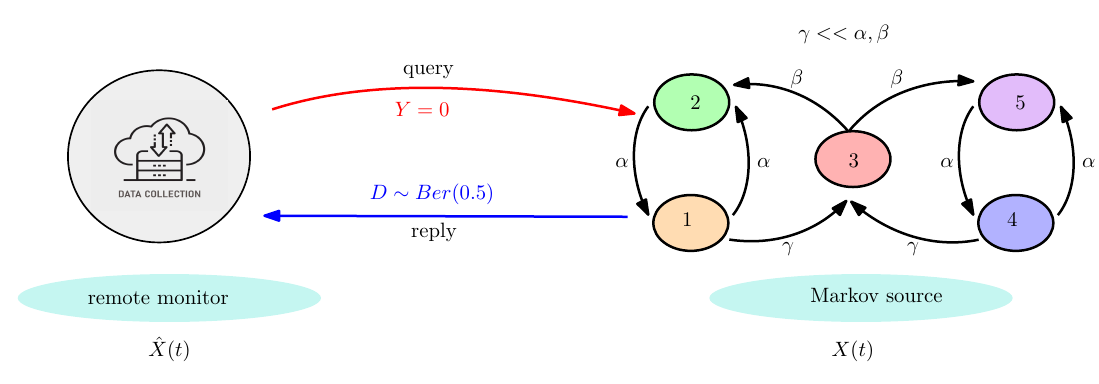}
    \caption{Query-based sampling with feedback delays.}
    \label{fig:query_waiting}
\end{figure}

To understand why waiting helps in this scenario, let us consider the following example shown in Fig.~\ref{fig:query_waiting}. In here, suppose our most recent sample is from state $3$ and it was received with zero delay. When in state $3$, states $2$ and $5$ are equally likely, hence there is a $50\%$ chance that even the MAP estimator may be wrong. Now, suppose we immediately took a sample (state $3$) and  this sample was subjected to the maximum delay. While transmitting the sample suppose the chain jumped to state $2$ whereas our MAP estimate used state $5$ in this case. Then, we will be in an erroneous state for a long duration until we obtain a fresher sample. However, if we had waited for sometime before sampling after obtaining a sample from state $3$ with zero delay, then we will be mostly likely sampling from the correct side of the CTMC (state 2 or state 5) after the chain had transitioned. 

This work shows that waiting helps to maximize freshness when there are delays. However, they also uncover a hidden drawback behind this freshness gain. That is, in order to maximize freshness, the receiver tries to avoid sampling less stable (less probable) states, thus creating an observation bias towards more probable states.

\subsubsection{Belief MDPs}
When the metric of interest is AoII, sampling strategies often rely on the exact value of the AoII process to make the sampling decisions. Since AoII requires perfect knowledge of both the source status and the estimates, this is not possible for pull-based systems when transmission delays are involved. Hence, this requires the system to maintain a sufficient statistic called the \emph{belief} which represents the joint distribution of the source state and the age process. This setup was studied in \cite{ismail_map} where they propose a belief-based MAP estimator and formulate the sampling problem as belief Markov decision process (MDP). Additionally, they propose two belief-dependent sampling policies where one uses a deep reinforcement learning framework and other relies on a threshold policy based on the expected instantaneous AoII. They show that these belief-dependent policies outperform belief-agnostic schemes. 

\section{Resource Utilization}\label{sec:utility}
The works discussed so far were primarily focused on mirroring the stochastic source at the destination and used the freshness metrics to evaluate the efficacy of this tracking procedure. However, the main goal of tracking a source is to ultimately use the tracked status to take well-informed decisions. For example, in a power plant, one may need to track its core temperature and take control decisions based on the tracked temperature so as to regulate it. These control decisions will alter the dynamics of the process and thus the effect of these decisions must also be accounted for simultaneously. More precisely, we need to account for utility of the application as well. In this regard, utility maximization has been extensively studied in the domain of resource allocation and job assignment of compute units \cite{subhankar_MM, kevin_tactical_edge, Melih_exhausted_workers, Markov_machines, revMax, stavros_queue_stability, subhankar_task_preempt}. In this section, we highlight a few works that look at the problem from this perspective.

\subsection{Markov Machines}
Compute units are traditionally modeled as Markov sources and are hence referred to as Markov machines (MM) in the literature. In most cases, the underlying state space of these MM are assumed to be binary and oscillate between \emph{free} and \emph{busy} states. The transitions from the busy state to a free state can be viewed as completing a processing job or task submitted to the machine. Since in many scenarios compute units are shared among multiple users, the ambient transition from free to busy states can be viewed as job submissions coming from other users and is commonly referred to as internal job arrivals. Some works such as \cite{Melih_exhausted_workers} also consider that these machines have several processing speeds as well. For these machines, the external job submission requests are usually assumed to be coming from a Poisson process. The goal is to track the state of these machines and allocate these external jobs so as to maximize the utility of the Markov machines.

\subsection{Utility Metrics}
Timeliness measures how well we are doing with respect to tracking, and utility measures how well these tracked estimates are used to accomplish the task of interest. The works in \cite{Markov_machines} and \cite{revMax} introduce several such metrics to quantify the utility in these MMs.

\subsubsection{False Acceptance Ratio (FAR)}
Upon arrival of a new job request, based on estimates of the MM, the job may be accepted or rejected for processing. For example, if we consider a bufferless system, then jobs may be accepted if our estimate of the MM is indicating that the machine is free and rejected otherwise. However, if we choose to accept the job and the machine was actually busy, then we will have to discard the new job, and hence must be penalized. This event is known as a \emph{false acceptance}. Now, to formally define the metric, let $N_{A}(T)$ denote the total number of jobs that were accepted by time $T$ and let $N_{FA}(T)$ denote the numbers of jobs that were falsely accepted by time $T$. Then, the FAR metric is defined as follows,
\begin{align}
      \text{FAR}= \e\left[\limsup_{T\to\infty}\frac{N_{FA}(T)}{N_A(T)}\right].
\end{align}
The tracking and job submission policies must be designed to minimize the above quantity.

\subsubsection{False Rejection Ratio (FRR)}
FRR metric is defined similarly to FAR metric but for the event where we reject a job based on our estimate  even though the machine was actually free. This event is termed as  a \emph{false rejection} and the FRR metric is defined as follows,
\begin{align}
    \text{FRR}= \e\left[\limsup_{T\to\infty}\frac{N_{FR}(T)}{N_R(T)}\right].
\end{align}
In general, lower FRR indicates that our system is performing well.

\subsubsection{Average Revenue per Unit Job}
Suppose each time a job is successfully completed by the machine a revenue of $r_s$ is generated and in the event a job was submitted when the machine was actually busy, a cost of $c_d$ must be paid. Then the average revenue generated per unit job of a MM is defined as,
\begin{align}
    R=\e\left[\lim_{T\to\infty}\frac{r_s S(T)-c_dD(T)}{N(T)}\right],
\end{align}
where $S(T)$ is the number of successfully completed jobs, $D(T)$ is the number of jobs that had to be discarded because the MM was actually busy and $N(T)$ is the total number of jobs that arrived by time $T$. Under stationary job submission policies the above quantity is well defined and is proportional to the average revenue generated per unit time if the job arrival process is a renewal process.

\subsection{Monitoring Multiple Markov Machines}
\begin{figure}
    \centering
    \includegraphics[width=\columnwidth]{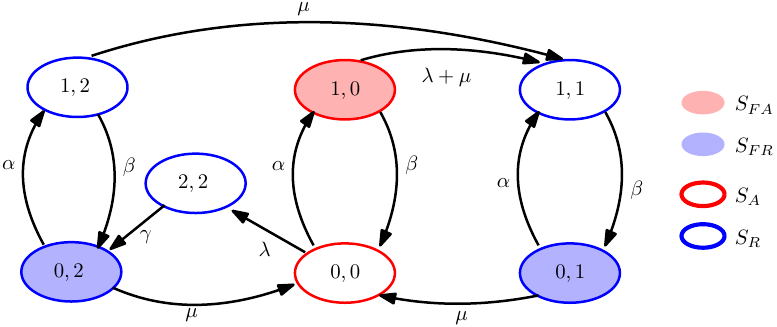}
    \caption{Combined state space $(X(t),\hat{X}(t))$ of a Markov machine with Poisson job arrival ($\lambda$), exponentially distributed sampling times (rate $\mu$) and instantaneous feedback.}
    \label{fig:MM_states}
\end{figure}

The work in \cite{Markov_machines} studied the relationship between the FAR and FRR metrics, with the BF metric under the FWC definition when monitoring multiple MMs under a query-based sampling process with exponentially distributed sampling times $\mu$ and instantaneous feedback. In here, they considered a Poisson job arrival process with rate $\lambda$ and the MM was modeled as binary CTMC that oscillates between free (state $0$) and busy (state $1$) states with rate $\alpha$ and $\beta$. Here, $\alpha$ denotes the internal job arrival rate and $\beta$ denotes the processing power of the MM. Additionally, when an external job is being processed, the MM is assumed be in another state denoted by state $2$ with processing rate $\gamma$. By treating the combined state $(X(t),\hat{X}(t))$ as a two-dimensional CTMC (see Fig.~\ref{fig:MM_states}) whose stationary distribution is given $\bm\sigma=\{\sigma_i\}_i$, the following relationships were established,
\begin{align}
    \text{FAR}=\frac{\sum_{i\in S_{FA}}\sigma_i}{\sum_{i\in S_A}\sigma_i},\quad
    \text{FRR}=\frac{\sum_{i\in S_{FR}}\sigma_i}{\sum_{i\in S_R}\sigma_i},
\end{align}
where $S_A$ are the set of states where jobs are accepted and $S_{FA}$ are the states where jobs are falsely accepted. Similarly, $S_R$ are the states where jobs are rejected and $S_{FR}$ are the states where jobs are falsely rejected. Using these representations, they show that average staleness denoted by $\e[\tilde{\Delta}]=1-\e[F_c]$ can be bounded as follows,
\begin{align}
     \e[\tilde{\Delta}]\leq \text{FAR}+\text{FRR}.
\end{align}
Therefore, minimizing FAR and FRR metrics can potentially maximize freshness as well. Despite this interesting relationship, they further show that a policy designed to minimize the sum of FAR and FRR metrics is not optimal for freshness and vice versa. Moreover, they show that since job submission alters the dynamics of the Markov source, always increasing sampling rate  does not necessarily increase the freshness as in Section \ref{sec:pull_query_inst}. Though there is some synergy between freshness and utility, these results suggested that freshness alone is not sufficient for utility maximization.

\subsection{Job Queues}
\begin{figure}
    \centering
    \includegraphics[width=\columnwidth]{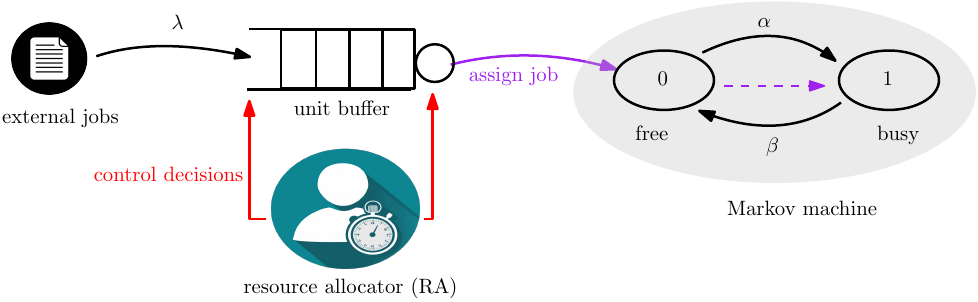}
    \caption{Job assignment to a Markov machine with query-based sampling and unit buffer.}
    \label{fig:unit_buffer_job}
\end{figure}

So far, we have considered only a bufferless system. In the presence of a job queue, the job submission policies are significantly different. The work in \cite{revMax} looks into the design of job submission policies to maximize the average revenue of MMs. To simplify the model, they considered a unit-buffer and rejected any incoming jobs when the buffer is full. A Poisson job arrival process (rate $\lambda$) is considered along with a query-based sampling process with exponentially distributed inter-sampling times (rate $\mu$). In here, once a job is accepted, it is held in the buffer until job submission. Based on the most recently received state sample (say $i$) and how long ago that sample was made (age of our estimate $u$), a resource allocator decides when to submit the buffered job ($\tau_{i,u}$). In particular, if no new samples were obtained before $\tau_{i,u}$ time has elapsed, then the job will be submitted to the MM at the end of $\tau_{i,u}$ time duration. If a new update was received while waiting, then the waiting time period has to be adjusted based on this new observation and its age. The state space in this case is therefore two-dimensional and one of the dimensions is continuous. The system model for this problem set up is illustrated in Fig.~\ref{fig:unit_buffer_job}.

To find the average revenue, the reward process is broken down into reward cycles.
Once a job is accepted, it will undergo a semi-Markovian reward process which would end when the job is submitted to the MM. At the end of the reward cycle, the process may result in a revenue of $r_s$ if the job was successfully processed by the MM or a cost of $c_d$ if the job was discarded by the MM because it was busy. In either case, during these reward cycles a certain number of jobs will also be lost because the buffer was full.   By separating these reward cycles based on the estimate of the MM when they were initiated, they show that the average revenue will be given by, 
 \begin{align}
    R=\frac{\sum_{i=0}^1p_i\e[R(i,U)]}{1+\sum_{i=0}^1p_i\e[L(i,U)]},
\end{align}
where $p_i$ is the probability of accepting a job when $\hat{X}(t)=i$, $U\sim Exp(\lambda+\mu)$ is the age of the observation, $R(i,U)$ is the expected revenue generated and $L(i,U)$ is the expected number of jobs lost because the buffer was full, for a reward cycle initiated with observation $i$ and age $U$. The goal is find the set of waiting times $\tau_{i,u}$ that must be employed to maximize $R$. By using the Dinkelbach method to linearize the objective, they show that the optimal waiting times either follow a \emph{switching} structure or a \emph{threshold} structure. A switching policy either immediately submits a job to the MM or never submits a job until a new observation is made. On the other hand, a threshold structure would adjust its waiting time based on the age of the estimate. In particular, if the threshold was $\eta$, the waiting time $\tau_{i,u}=\max\{\eta-u,0\}$. They show through numerical results, that these structured policies outperform a simple job submission policy constructed solely based on the MAP estimate of the system (i.e., wait until the MAP estimate says the MM is free to submit a job). Therefore, maximizing freshness alone is again insufficient when utility of the application is important.

\subsection{Multi-User Markov Machines}
The works discussed so far focused on maximizing the utility of one user who is submitting jobs to the MM. This study was extended to the multi-user regime by \cite{stavros_queue_stability} where they considered a single Markov machine oscillating between \emph{free} and \emph{busy} states but is shared among $N$ users. Each user stochastically submits jobs to a server where they are queued up in dedicated job queues. The problem is studied in the discrete domain where at the beginning of each time slot the server has the option to sample the MM by paying a cost. Once sampled, the status of the MM is immediately revealed to the server. If the server finds that the MM is free, then it will select a user with a non-empty job queue and submit a job from that queue. Once a submitted job is completed by the MM, it would send an acknowledgment to indicate its completion. This enables the server infer exactly if the MM is processing a job it has submitted or not. However, upon completion of a job, the MM may transition into either free or busy states probabilistically. Thus, the server would not know if the MM is free or not in the next time slot, and hence it would have to sample again to find its exact status. 


\subsubsection{Age of Job Completion}
\begin{figure}
    \centering
    \includegraphics[width=\columnwidth]{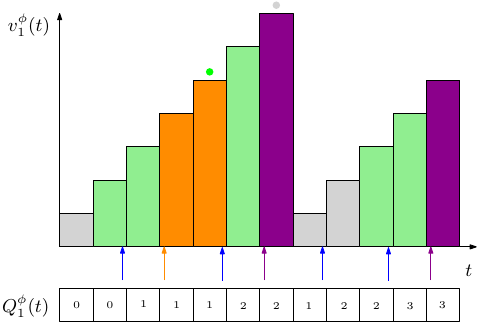}
    \caption{Evolution of the age of job completion with time for a system with 2 users. $Q_i^\phi(t)$ denotes the status of the queue of the first user. The blue arrows indicate the arrival of a new job from user $1$. The magenta and orange arrows represent sampling and job submission, from user $1$ and user $2$, respectively.  The colored block of these two colors represent which user the MM is currently serving. The gray blocks indicate the MM was busy with an internal job and green blocks indicate it is free. The colored dots represent the state to which the MM transitions after the external job is completed.}
    \label{fig:age_of_job_comp}
\end{figure}

Rather than focusing on metrics such as FAR, FRR or revenue, the goal here is to maximize the number of jobs completed per unit-time and ensure fairness among all users. If the goal was to maximize revenue and if one of the users submits jobs at a faster rate, then the server will mostly favor that user. It will starve the other users. To address this issue and to enforce fairness, the authors introduced a new metric called \emph{age of job completion}. To formally define the metric, let $b_i^{\phi}(t)=1$ indicate the event where a job submitted by user $i$ was successfully completed in time slot $t$ where $\phi$ denotes the job submission policy under consideration. Then, age of job completion for the $i$th user is defined as $v_i^\phi(t)=t-\sup\{t':t'<t, b_i^\phi(t')=1\}$. Fig.~\ref{fig:age_of_job_comp} illustrates the evolution of this quantity. Using this, the average age of job completion for the $i$th user is defined as,
\begin{align}
    \Delta_i^{\phi}=\limsup_{T\to \infty}\frac{1}{T}\sum_{t=1}^T\e[v_i^\phi(t)].
\end{align}
Let $\mu_\phi(t)$ denote the event that the server choses to sample the MM at time slot $t$ and let $L$ denote the sampling cost paid per sample. Then, the average sampling cost is defined as,
\begin{align}
    S^\phi=\limsup_{T\to\infty}\frac{L}{T}\e[\mu_\phi(t)].
\end{align}
The goal of this work is to minimize the total cost given by, 
\begin{align}
    S^\phi+\frac{1}{N}\sum_{i=1}^N\Delta_i^\phi
\end{align}
In this work, the authors evaluate the above metric under an adaptive randomized policy (sampling is done probabilistically and a user from among the set of users with non-empty queues is chosen based on a probability distribution) and a max-age policy with adaptive randomized sampling (sampling is done probabilistically and scheduling gives priority to the user with the highest age).

\subsubsection{Queue Stability}
For the above problem, the authors also study the stability of the job queues induced by job submission policies they considered. Let $a_i(t)$ denote the event that the $i$th user submitted a job request to the server in time slot $t$. Then, the number of jobs in the queue of the $i$th user is denoted by $Q_i^\phi(t)$ and can be defined as,
\begin{align}
    Q_i^\phi(t+1)=\max\{Q_i^\phi(t)-b_i(t),0\}+a_i(t).
\end{align}
To formally define the stability in this framework, let $x(t)$ denote the state of the MM maintained at the server and let $\gamma(t)$ denote the number of slots since the server  last knew the true state of the MM. Then, under the randomized job submission policies considered $y(t)=(\{Q_i^\phi(t)\}_{i=1}^N,\{v_i^\phi(t)\}_{i=0}^N,x(t),\gamma(t))$ will also form a Markov chain. Hence, the system is assumed to be stable only if all the recurrent states of $\{y(t)\}_{i=1}^\infty$ are positive recurrent. For the considered adaptive randomized policies and max-age policies, the authors derive sufficient conditions for stability using Lyapunov drift conditions.

\subsection{Preemptive Scheduling}
Task preemption is another important consideration in the design of job submission policies. This problem is studied in \cite{subhankar_task_preempt} for task specific machine networks where multiple user groups share a network of machines each of which is specialized for a certain task. Suppose there are $N$ user groups each with cardinality $M_i$ and $M$ users in total with $M\leq \sum_{i=1}^NM_i$ (users may fall into multiple groups). Then, each user in each group stochastically submits jobs to a central server which maintains a unit-buffer for each individual of every group. If a certain user belongs to $k$ groups, then it will have $k$ dedicated buffers at the central server. Once a buffer is full, any new coming jobs are assumed to be dropped by the server.

In here, the authors consider that jobs are only submitted through the central server and whenever a job is completed, the server will be acknowledged. Therefore, in contrast to the previously discussed works, there is no internal job arrival process and the status of the machines are known by the server at all times. In addition to job submission, they also allow the central server the ability to preempt and resume tasks: an ongoing job can be interrupted to cater a high priority job and the interrupted job is stored in its corresponding buffer to be resumed later from where it left off instead of being discarded. To facilitate the design of job submission policies in this setting, they introduce a new metric called the \emph{age of job} which is different from the previously defined age of job completion. This metric quantifies the time duration which a job spends in its buffer until it is served. To define this metric, let $a_j^i(t)=1$ denote the event that user $j$ from the $i$th group submitted a job request to the central server in the time slot $t$ and $a_j^i(t)=0$ indicate that no job was submitted from that user. Let $d_j^i(t)=1$ indicate that a job from user $j$ in the $i$th group completed its job at end of time slot $t$, and otherwise let $d_j^i(t)=0$. Then, the age of job metric for user $j$ in the $i$th group is denoted by $\Delta_j^i(t)$, and is defined as,
\begin{align}
    u_j^i(t)&=\sup\{t'|t'<t, d_j^i(t')=1\},\\
    \bar{u}_j^i(t)&=\inf\{t'|u_j^i(t)<t'\leq t, a_j^i(t')=1\},\\
    \Delta_j^i(t)&=\begin{cases}
        t-\bar{u}_j^i(t),&\text{if}~\bar{u}_j^i(t)<\infty,\\
        0,&\text{if}~\bar{u}_j^i(t)=\infty,
    \end{cases}
\end{align}
where the infimum of an empty set is assumed to be $\infty$. The goal of this work is to minimize the weighted average age of job defined by,
\begin{align}
    \Delta^{avg}=\limsup_{T\to\infty}\frac{1}{T}\sum_{t=1}^T\sum_{i=1}^N\sum_{j=1}^{M_i}\e[w_j^i\Delta_j^i],
\end{align}
subject to the constraints,
\begin{align}
    \sum_{j=1}^{M_i}c_j^i(t)&\leq\bar{M}_i, \quad \forall t\in \mathbb{N},~\forall i\in\{1,2,\dots,N\},\\
    \sum_{i=1}^{N}\sum_{j=1}^{M_i}c_j^i(t)&\leq\bar{M}, \quad\forall t\in \mathbb{N},
\end{align}
where $w_j^i$ are job priorities, $\bar{M}_i$ is the maximum number of jobs the $i$th machine network can process concurrently, $\bar{M}$ is the maximum number of jobs the central server can cater simultaneously, and $c_j^i(t)=1$ if a job from user $j$ from group $i$ is currently being processed and otherwise $c_j^i(t)=0$. To minimize the above objective function, they propose a max-weight policy derived by minimizing the one-slot Lyapunov drift. Moreover, when the service times are geometric, they formulate the problem as a restless multi-armed bandit problem and show that the problem is indexable. In this case, they give a Whittle index policy and for general service time distributions, they propose a Whittle index policy with a max-weight fallback where they use the weights derived from their max-weight policy when Whittle indices cannot be computed. Comparison with another index-based policy known as the net-gain maximization (NGM) policy shows that the max-weight based policies outperform the NGM policy when the scale of the system is small. However, as system size grows the NGM policies becomes asymptotically better.

\section{Conclusion and Future Directions}
In this paper, we explored several freshness metrics studied in the literature and investigated the key insights derived when using these freshness-based objectives to design tracking policies for remote estimation. Explicitly focusing on Markov machines, we saw that these conventional freshness metrics were inadequate to maximize utility of those systems as the control decisions made using the tracked states affected the dynamics of the observed stochastic process. We then discussed new metrics, some of which have been inspired by AoI, that have emerged to handle the utility maximization problems in these systems. Now, we discuss a few open research directions in this realm.

\subsection{Unbiased Freshness metrics}
In Section \ref{sec:query_delays}, we highlighted that in pull-based update systems, freshness-optimal policies can induce sampling biases towards high probable states. This bias persists in both the BF metric and the AoII metric. Traditional definitions of the above two metrics do not account for these biases and sometimes can be damaging to the system performance. For instance, going back to the power-plant example where the core objective was temperature regulation, temperature spikes may be a rare occurrence in that system. But these temperature spikes need to be identified as quickly as possible and rectified. Therefore, if our tracking policy intentionally avoids sampling these states because they are rare, then it can be detrimental to the system in the long-run. Hence, there is a need to define unbiased freshness metrics for such systems. These unbiased freshness metrics must measure the efficacy of the tracking process while treating all source states fairly.

\subsection{Proactive Sampling Policies}
In the presence of delays, the pull-based sampling policies we have seen so far only consider that the next query is sent after receiving the response to the previous query. In push-based systems, we have seen that an early-sampling strategy may be more suitable when there are feedback delays. The same intuition holds for pull-based systems as well. In here, the sampling policies must proactively send queries even before receiving the response for the previous query. In such systems, the queuing models for these queries must be carefully thought out as they add another layer of complexity to the original problem.

\subsection{Joint Tracking and Utilization}
In the works discussed so far, the tracking and the job submission policies where mostly independent. However, since the tracking process affects the control decisions made and since these control decisions affect the dynamics of the source, one needs to jointly design the tracking an job submission policies in order to maximize utility.

\subsection{Utilization With Job Queues}
Even though queue stability was introduced, the works discussed previously did not consider job submission policies that depend on the queue lengths. In the unit-buffer scenario, we saw that waiting helps to maximize the revenue of MM. This same problem can be explored in a higher dimension when the size of the queue is allowed to be $J>1$. In here, the waiting times would then depend on the number of jobs in the queue, age of estimates and the last sample state of the MM. 

\bibliographystyle{unsrt}
\bibliography{refs}

@INPROCEEDINGS{AoI_self_drive,
	author      ={C. Xu and Q. Xu and J. Wang and K. Wu and K. Lu and C. Qiao},
	booktitle   ={IEEE Infocom},
	title       ={{AoI}-centric task scheduling for autonomous driving systems},
	year        ={2022},
	month      	={May}}

@ARTICLE{yuan_towards,
  author={Yuan, A. and Hu, Z. and Zhang, Q. and Sun, Z. and Yang, Z.},
  journal={IEEE Journal on Selected Areas in Communications}, 
  title={Towards the age in Cislunar Communication: an {AoI}-Optimal Multi-Relay Constellation with Heterogeneous Orbits}, 
  month={May},
  year={2024},
  volume={42},
  number={5},
  pages={1420-1435}}

@ARTICLE{sahan-cislunar,
    author      ={ S. Liyanaarachchi and S. Mitrolaris and P. Mitra and S. Ulukus},
    title       ={6{G} at 1/6G: A Review and Future Directions for Cislunar Communications},
    journal     ={IEEE Communications Magazine }, 
    year        ={2025},
    month       ={September},
    volume      ={63},
    number      ={9},
    pages       ={110-116}
}

@ARTICLE{yates2020age,
    author      ={R. D. Yates and Y. Sun and D. R. Brown and S. K. Kaul and E. Modiano and S. Ulukus},
    title       ={Age of Information: An Introduction and Survey},
    journal     ={IEEE Journal on Selected Areas in Communication}, 
    year        ={2021},
    month       ={May},
    volume      ={39},
    number      ={5},
    pages       ={1183-1210}
}

@ARTICLE{age1,
    author      ={A. Kosta, N. Pappas and V. Angelakis},
    title       ={Age of information: A new concept, metric, and tool.},
    journal     ={Foundations and Trends in Networking}, 
    year        ={2017},
    month       ={November},
    volume      ={12},
    pages       ={162-259}
}

@book{age2,
    author = {Y. Sun and I. Kadota and R. Talak and E. H. Modiano},
    title = {Age of information: A new metric for information freshness.},
    publisher ={Springer Cham},
    year = {2020}
}

@article{AoII2019,
    title={The Age of Incorrect Information: A New Performance Metric for Status Updates},
    author={A. Maatouk and S. Kriouile and M. Assaad and A. Ephremides},
    journal={IEEE/ACM Transactions on Networking},
    volume={28},
    number={5},
    pages={2215-2228},
    month={October},
    year={2020}}

@INPROCEEDINGS{AoII_Markov,
	author      ={C. Kam and S. Kompella and A. Ephremides},
	booktitle   ={IEEE Infocom},
	title       ={Age of Incorrect Information for Remote Estimation of a Binary {Markov} Source},
	year        ={2020},
	month      	={July}}

@INPROCEEDINGS{melih_BF_gossip,
	author      ={M. Bastopcu and B. Buyukates and S. Ulukus},
	booktitle   ={IEEE Globecom},
	title       ={Gossiping with Binary Freshness Metric},
	year        ={2021},
	month      	={December}}

@INPROCEEDINGS{melih_BF_cache,
	author      ={M. Bastopcu and S. Ulukus},
	booktitle   ={Asilomar Conference},
	title       ={Maximizing Information Freshness in Caching Systems with Limited Cache Storage Capacity},
	year        ={2020},
	month      	={November}}

@INPROCEEDINGS{melih_BF_Inf,
	author      ={M. Bastopcu and S. Ulukus},
	booktitle   ={IEEE Infocom},
	title       ={Timely Tracking of Infection Status of Individuals in a Population},
	year        ={2021},
	month      	={May}}

@article{melih_IF_CUS,
    title={Information Freshness in Cache Updating Systems},
    author={M. Bastopcu and S. Ulukus},
    journal={IEEE Transactions on Wireless Communications},
    volume={20},
    number={3},
    pages={1861-1874},
    month={March},
    year={2021}}

@ARTICLE{nail_QS,
    author      ={N. Akar and S. Ulukus},
    title       ={Query-Based Samping of Heterogeneous 
 {CTMCs}: Modeling and Optimization with Binary Freshness},
    journal     ={IEEE Transactions on Communications}, 
    year        ={2024},
    month       ={December},
    volume      ={72},
    number      ={12},
    pages       ={7705-7714}
}

@INPROCEEDINGS{AoI_Markov,
	author      ={C. Kam and S. Kompella and G. D. Nguyen and J. E. Wieselthier and A. Ephremides},
	booktitle   ={IEEE Infocom},
	title       ={Towards an effective age of information: Remote estimation of a {Markov} source},
	year        ={2018},
	month      	={April}}

@INPROCEEDINGS{ismail_map,
	author      ={I. Cosandal and S. Ulukus and N. Akar},
	booktitle   ={IEEE ICC},
	title       ={Joint Age-State Belief is All You Need: Minimizing {AoII} via Pull-Based Remote Estimation},
	year        ={2025},
	month      	={June}}

@INPROCEEDINGS{Markov_machines,
	author      ={S. Liyanaarachchi and S. Ulukus},
	booktitle   ={IEEE ISIT},
	title       ={Optimum Monitoring and Job assignment with Multiple {Markov} Machines},
	year        ={2025},
	month      	={June}}

@INPROCEEDINGS{revMax,
  author={Liyanaarachchi, S. and Ulukus, S.},
  booktitle={WiOpt}, 
  title={Age of Estimates: When to Submit Jobs to a {M}arkov Machine to Maximize Revenue}, 
  year={2026},
 month={June}}

@ARTICLE{semantic_aware_POMDP,
    author      ={A. Zakeri and M. Moltafet and M. Codreanu},
    title       ={Semantic-Aware Sampling and Transmission in Real-Time Tracking Systems: A {POMDP} Approach},
    journal     ={IEEE Transactions on Communications}, 
    year        ={2025},
    month       ={July},
    volume      ={73},
    number      ={7},
    pages       ={4898-4913}
}

@ARTICLE{age_constrained_transmission,
    author      ={E. Fountoulakis and M. Codreanu and A. Ephremides and N. Pappas},
    title       ={Joint Sampling and Transmission Policies for Minimizing Cost under {AoI} Constraints},
    journal     ={Entropy}, 
    year        ={2024},
    month       ={November},
    volume      ={26},
    number      ={12},
    pages       ={1018}
}

@article{iot_aoi_2019,
  title={On the role of age of information in the Internet of Things},
  author={M. A. Abd-Elmagid and N. Pappas and H. S. Dhillon},
  journal={IEEE Communications Magazine},
  volume={57},
  number={12},
  pages={72-77},
  month={December},
  year={2019}}

@INPROCEEDINGS{ys17,
	author      ={Y. Sun and E. Uysal and R. D. Yates and C. E. Koksal and N. B. Shroff},
	booktitle   ={IEEE Infocom},
	title       ={Update or wait: How to keep your data fresh},
	year        ={2016},
	month      	={April}
}

@ARTICLE{early_sample,
    author      ={S. Liyanaarachchi and S. Ulukus},
    title       ={The Role of Early Sampling in Age of Information Minimization in the Presence of {ACK} Delays},
    journal     ={IEEE Transactions on Information Theory}, 
    year        ={2024},
    month       ={September},
    volume      ={70},
    number      ={9},
    pages       ={6665-6678}
}

@INPROCEEDINGS{rts2012,
	author      ={S. K. Kaul and R. D. Yates and M. Gruteser},
	booktitle   ={IEEE Infocom},
	title       ={Real-time status: How often should one update?},
	year        ={2012},
	month      	={March}
}

@INPROCEEDINGS{rtsms2012,
	author      ={R. D. Yates and S. K. Kaul},
	booktitle   ={IEEE ISIT},
	title       ={Real-time status updating: Multiple sources},
	year        ={2012},
	month      	={July}
}

@INPROCEEDINGS{lts2015,
	author      ={R. D. Yates},
	booktitle   ={IEEE ISIT},
	title       ={Lazy is timely: Status updates by an energy harvesting source},
	year        ={2015},
	month      	={June}
}

@ARTICLE{cyclic_scheduler_design,
    author      ={S. Liyanaarachchi and S. Ulukus and N. Akar},
    title       ={Cyclic Scheduler Design for Minimizing Age of Information in Massive Scale Networks Susceptible to Packet Errors},
    journal     ={IEEE Transactions on Information Theory }, 
    year        ={2026},
    month       ={June},
    volume={72},
    number={6},
    pages={3927-3949}
}

@ARTICLE{shared_servers,
    author      ={S. Liyanaarachchi and S. Ulukus and N. Akar},
    title       ={Scheduling Policies in a Multisource Status Update System With Dedicated and Shared Servers},
    journal     ={IEEE Internet of Things Journal}, 
    year        ={2025},
    month       ={July},
    volume={12},
    number={13},
    pages={22772-22785}
}

@INPROCEEDINGS{yates21gossip,
    title={The Age of Gossip in Networks}, 
    author={R. D. Yates},
    booktitle={IEEE ISIT},
    month={July},
    year={2021}
}

@INPROCEEDINGS{query_delays,
  author={Liyanaarachchi, S. and Ulukus, S. and Akar, N.},
  booktitle={IEEE ISIT}, 
  title={Utilizing the Perceived Age to Maximize Freshness in Query-Based Update Systems}, 
  year={2026},
 month={June}}

@ARTICLE{gossip_survey,
  author={Kaswan, P. and Mitra, P. and Srivastava, A. and Ulukus, S.},
  journal={IEEE Transactions on Communications}, 
  title={Age of Information in Gossip Networks: A Friendly Introduction and Literature Survey}, 
  year={2025},
  volume={73},
  number={8},
  pages={6200-6220},
  month={August}}

@INPROCEEDINGS{aoi_zero,
  author={Kaul, S. and Gruteser, M. and Rai, V. and Kenney, J.},
  booktitle={IEEE SECON}, 
  title={Minimizing age of information in vehicular networks}, 
  year={2011},
  month={June}}

@INPROCEEDINGS{VIA,
  author={Salimnejad, M. and Kountouris, M. and Ephremides, A. and Pappas, N.},
  booktitle={WiOpt}, 
  title={Version Innovation Age and Age of Incorrect Version for Monitoring {Markovian} Sources}, 
  year={2024},
  month={October}}

@ARTICLE{VIA2,
  author={Salimnejad, M. and Kountouris, M. and Ephremides, A. and Pappas, N.},
  journal={IEEE Transactions on Communications}, 
  title={Age of Information Versions: A Semantic View of {Markov} Source Monitoring}, 
  year={2025},
  volume={73},
  number={12},
  pages={14486-14502},
  month={December}}

@INPROCEEDINGS{AoS, 
      title={How Far Back in Time a Digital Twin Reflects the State of the Physical Object: Age of Staleness}, 
       booktitle={IEEE ITW},
      author={I. Cosandal and S. Ulukus},
       year={2026},
  month={November}}

@ARTICLE{AMC_method,
  author={Akar, N. and Gamgam, E. O.},
  journal={IEEE Communications Letters}, 
  title={Distribution of Age of Information in Status Update Systems With Heterogeneous Information Sources: An Absorbing {Markov} Chain-Based Approach}, 
  year={2023},
  volume={27},
  number={8},
  pages={2024-2028},
 month={August}}

@ARTICLE{age_SHS,
  author={Yates, R. D. and Kaul, S. K.},
  journal={IEEE Transactions on Information Theory}, 
  title={The Age of Information: Real-Time Status Updating by Multiple Sources}, 
  year={2019},
  volume={65},
  number={3},
  pages={1807-1827},
  month={March}
}

@ARTICLE{SHS,
  author={J. P. Hespanha},
  journal={IEEE Proceedings - Control Theory and Applications}, 
  title={Modelling and Analysis of Stochastic Hybrid Systems}, 
  year={2007},
  volume={153},
  number={5},
  pages={520-535},
  month={January}
}

@ARTICLE{gossip_nets,
  author={Buyukates, B. and Bastopcu, M. and Ulukus, S.},
  journal={IEEE Journal on Selected Areas in Information Theory}, 
  title={Version Age of Information in Clustered Gossip Networks}, 
  year={2022},
  volume={3},
  number={1},
  pages={85-97},
 month={March}}

@INPROCEEDINGS{gossip_grid,
  author={Srivastava, A. and Ulukus, S.},
  booktitle={Allerton Conference}, 
  title={Age of Gossip on a Grid}, 
  year={2023},
 month={September}}

@INPROCEEDINGS{gossip_ring,
  author={Srivastava, A. and Ulukus, S.},
  booktitle={IEEE MILCOM}, 
  title={Age of Gossip on Generalized Rings}, 
  year={2023},
  month={October}}

@INPROCEEDINGS{query_aoi,
  author={Holm, J. and Kalør, A. E. and Chiariotti, F. and Soret, B. and Jensen, S. K. and Pedersen, T. B. and Popovski, P.},
  booktitle={IEEE ICC}, 
  title={Freshness on Demand: Optimizing Age of Information for the Query Process}, 
  year={2021},
  month={June}}

@INPROCEEDINGS{query_vaoi,
  author={Delfani, E. and Pappas, N.},
  booktitle={WiOpt}, 
  title={Semantics-Aware Status Updates with Energy Harvesting Devices: Query Version Age of Information}, 
  year={2024},
  month={October}}

@ARTICLE{ys19,
    author      ={Y. Sun and Y. Polyanskiy and E. Uysal},
    title       ={Sampling of the {W}iener Process for Remote Estimation Over a Channel With Random Delay},
    journal     ={IEEE Transactions on Information Theory}, 
    year        ={2020},
    month       ={Februaury},
    volume      ={66},
    number      ={2},
    pages       ={1118-1135}
}

@INPROCEEDINGS{unified_sampling,
  author={Jiang, Z. and Zhou, S. and Niu, Z. and Yu, C.},
  booktitle={IEEE Infocom }, 
  title={A Unified Sampling and Scheduling Approach for Status Update in Multiaccess Wireless Networks}, 
  year={2019},
  month={May}}

@INPROCEEDINGS{aoee,
  author={Mitrolaris, S. and Banerjee, S. and Ulukus, S.},
  booktitle={IEEE Infocom}, 
  title={Age-Based Scheduling for a Memory-Constrained Quantum Switch}, 
  year={2026},
  month={May}}

@INPROCEEDINGS{aoe,
  author={Ceran, E. T.},
  booktitle={IEEE Infocom}, 
  title={Age of Entanglement in Satellite Repeater Chains with Intermittent Availability}, 
  year={2026},
 month={May}}

@INPROCEEDINGS{aoqi,
  author={Welling, T. and Yener, A.},
  booktitle={IEEE ISIT}, 
  title={Age of Quantum Information: Fidelity-Aware Teleportation Scheduling}, 
  year={2026},
  month={June}}

@ARTICLE{beyond_martingale, 
      title={Beyond Martingale Estimators: Structured Estimators for Maximizing Information Freshness in Query-Based Update Systems}, 
      author={S. Liyanaarachchi and S. Ulukus and N. Akar},
      note={Available online at arXiv:2601.22098}}

@INPROCEEDINGS{structured_est,
  author={Liyanaarachchi, S. and Ulukus, S. and Akar, N.},
  booktitle={IEEE ITW}, 
  title={Structured Estimators: A New Perspective on Information Freshness}, 
  year={2025},
  month={September}}

@INPROCEEDINGS{multi_stage_est,
  author={Liyanaarachchi, S. and Ulukus, S. and Akar, N.},
  booktitle={IEEE Infocom}, 
  title={Multi-Stage Structured Estimators for Information Freshness}, 
  year={2026},
  month={May}}

@INPROCEEDINGS{Yates_tadam_queues,
	author      ={R. D. Yates},
	booktitle   ={IEEE Infocom},
	title       ={Age of information in a network of preemptive servers},
	year        ={2018},
	month      	={April}}

@INPROCEEDINGS{Yates_parallel_queues,
	author      ={R. D. Yates},
	booktitle   ={IEEE ISIT},
	title       ={Status Updates through Networks of Parallel Servers},
	year        ={2018},
	month      	={June}}

@ARTICLE{buffer_mngmt,
  author={Costa, M. and Codreanu, M. and Ephremides, A.},
  journal={IEEE Transactions on Information Theory}, 
  title={On the Age of Information in Status Update Systems With Packet Management}, 
  year={2016},
  volume={62},
  number={4},
  pages={1897-1910},
  month={April}}

@ARTICLE{ismail_aoii_multi_thresh,
  author={Cosandal, I. and Akar, N. and Ulukus, S.},
  journal={IEEE Transactions on Information Theory}, 
  title={Multi-Threshold AoII-Optimum Sampling Policies for Continuous-Time {Markov} Chain Information Sources}, 
  year={2025},
  volume={71},
  number={9},
  pages={6968-6988},
  month={September}}

@ARTICLE{ismail_aoii_amc, 
      title={Dual-Regime Absorbing {Markov} Chain Theory in Remote Estimation: Age-Minimizing Push Policies}, 
      author={I. Cosandal and S. Ulukus and N. Akar},
      note={Available online at arXiv:2606.32010}}

@INPROCEEDINGS{subhankar_preempt,
  author={Banerjee, S. and Ulukus, S.},
  booktitle={IEEE ISIT}, 
  title={When to Preempt in a Status Update System?}, 
  year={2024},
 month={July}}

@INPROCEEDINGS{heavy_tail_preemption,
  author={Li, A. and İnce, Y. and Uysal, E.},
  booktitle={IEEE ISIT}, 
  title={Taming the Heavy Tail: Age-Optimal Preemption}, 
  year={2026},
  month={June}}

@ARTICLE{preemption_revisited, 
      title={Preemption Revisited: Multi-Threshold Preemption Policies for {AoI} Minimization}, 
      author={S. Liyanaarachchi and S. Ulukus and N. Akar},
      note={Available online at arXiv:2605.16225}}

@INPROCEEDINGS{kevin_tactical_edge,
  author={Chan, K. and Deeb-Swihart, J. and Dwyer, M. and Graves, E. and Harding, S. and Tkachenko, O.},
  booktitle={IEEE MILCOM}, 
  title={Stochastic Resource Allocation Leveraging Adaptive Network Monitoring and Tactical Edge Networks}, 
  year={2025},
  month={October}}

@INPROCEEDINGS{subhankar_MM,
	author      ={S. Banerjee and S. Ulukus},
	booktitle   ={IEEE Infocom},
	title       ={Tracking and Assigning Jobs to a {Markov} Machine},
	year        ={2025},
	month      	={May}}

@INPROCEEDINGS{Melih_exhausted_workers,
  author={Sariisik, E. B. and Bastopcu, M. and Akar, N. and Ulukus, S.},
  booktitle={IEEE PIMRC}, 
  title={How to Maximize Efficiency in Systems with Exhausted Workers}, 
  year={2025},
 month={September}}

@INPROCEEDINGS{stavros_queue_stability,
  author={Mitrolaris, S. and Banerjee, S. and Ulukus, S.},
  booktitle={IEEE ICC}, 
  title={Age of Job Completion Minimization with Stable Queues}, 
  year={2026},
  month={May}}

@INPROCEEDINGS{subhankar_task_preempt,
  author={Banerjee, S. and Ulukus, S.},
  booktitle={WiOpt}, 
  title={Preemptive Scheduling for Age of Job Minimization in Task-Specific Machine Networks}, 
  year={2026},
  month={June}}

\end{document}